# Polarization-controlled transverse electron scattering in optical near fields

Paul Bittorf[1,ƚ], Fatemeh Chahsouri[1,2,ƚ *], Mitja Funk[1], Nahid Talebi[1,2*]

[1]*Institute of Experimental and Applied Physics, Kiel University, Kiel, Germany*

[2]*Kiel Nano, Surface, and Interface Science, KiNSIS, Kiel, Germany*

[ƚ] Paul Bittorf and Fatemeh Chahshouri contributed equally to this work.

*Email: talebi@physik.uni-kiel.de, chahshouri@physik.uni-kiel.de*

Optically-driven near-field interactions offer a unique opportunity to manipulate free-electron matter waves in space and time. Here, we demonstrate polarization-controlled transverse electron diffraction mediated by plasmonic near fields in an ultrafast scanning electron microscope. By coupling 10 keV electron pulses focused to approximately 35 nm to the optically driven near-field of a silver nanowire, we observe a pronounced redistribution of electrons in transverse momentum space, characterized by a curved depletion band and asymmetric maxima at opposite scattering angles, corresponding to transverse momenta of up to 152 times the free-space photon momentum. Remarkably, changing the polarization of the incident light transforms this diffraction-like response into a predominantly unidirectional electron deflection with distinctly different temporal dynamics. Combined electromagnetic and Maxwell–Schrödinger simulations reveal the microscopic origin of the transverse recoil in the spatially asymmetric, oscillating plasmonic near fields and predict correlated longitudinal and transverse momentum exchange. Our findings establish localized optical excitations as a means of engineering the momentum landscape of free-electron matter waves and introduce energy-filter-free ultrafast electron microscopy as a platform for investigating nanoscale electron–light interactions and developing optically programmable electron optics.

## Introduction

Over the past century, our understanding of how free electrons interact with light has evolved from a classical picture of point-like particles interacting with electromagnetic fields to a quantum framework that accounts for the wave nature of electrons [1–3] and provides a platform for studying nonlinear electron–light interactions [4,5]. Combining femtosecond laser pulses with transmission electron microscopy has enabled further breakthroughs, allowing the investigation of ultrafast optical dynamics at the nanoscale [6]. Since then, electron microscopy has been used to probe ultrafast material excitations, such as plasmons [7] and phonon polaritons [8], and has also emerged as a method for exploring quantum-coherent electron–light interactions [9–14].

Optical fields in free space or localized near-fields of nanostructures can control both the longitudinal [15] and transverse [16–20] momenta of free electrons. The longitudinal component of the optical near-field can modulate the phase of the electron wave packet through inelastic energy exchange, enabling temporal shaping of the electron wave packet, as demonstrated with photon-induced near-field electron microscopy (PINEM) [19]. In contrast, transverse momentum modulation enables spatial shaping of the electron wave packet and electron diffraction [21–24]. In free space, a standing transversal optical wave formed by two counterpropagating laser pulses can diffract electrons in the transverse direction to the electron trajectory, producing diffraction orders separated by twice the photon momentum, known as the Kapitza–Dirac effect [25–27]. The diffraction can also be achieved with obliquely propagating laser pulses [28], as demonstrated theoretically. Furthermore, structured optical fields, such as Hermite–Gaussian laser pulses, have been suggested to control both the longitudinal and transverse momentum of electron wave packets [29,30].

In addition to the transversal free-propagating optical waves, optical near-field oscillations have been shown theoretically as well to cause electron diffractions in the form of Kapitza-Dirac-like patterns [16], where the electron diffraction orders off the evanescent field could reach values up to 100 of the light momentum. In fact, via the near-field-induced phase modulation [31] the transverse momentum of electrons can be tuned by varying the laser polarization and direction of incidence [17] as well as the shape of the optical field [23,24]. Beyond linear momentum, chiral plasmonic fields [32,33] and rotating near-fields [20] can control furthermore the angular momentum of the electron wavefunction. These effects become particularly non-negligible at lower electron energies [34,35], where the transversal momentum transfer become more pronounced and influence the electron scattering angle $\varphi$ [36,37]. Theoretical studies have shown that recoil in localized optical near-fields depends on the electron velocity, the near-field distribution, and the optical excitation direction and polarization [17,18].

Ultrafast electron-light interactions using lower-energy electrons in scanning electron microscopes (SEMs) [38,39] and point-projection microscopes (PPMs) [40] have opened further new directions. Within ultrafast SEMs, it has been shown that by raster scanning a pulsed electron beam across the laser-excited near-field regions of a tungsten nanotip and a photonic resonator, the spatial profile of the optical near-fields can be mapped without energy filtering [41,42].

Here, we develop an ultrafast scanning electron microscope (USEM) equipped with a Schottky field-emission source driven by 30 fs ultraviolet laser pulses to investigate how the laser-induced optical near-field of a silver nanowire modifies the transverse shape of 10 keV electrons. Using optical-pump electron-probe measurements with a spatially focused electron beam (34.54 nm spot size) positioned near the nanowire axis, we observe pronounced transverse electron recoil under p-polarized laser excitation without raster scanning the electron probe. We attribute this recoil to the interaction of the electrons with the oscillating dipolar near-field of the excited plasmonic modes, which induces a transverse quiver motion and leads to the diffraction of the electron off the localized near-field. Our numerical results shows that the spatial profile of the electric field perpendicular to the nanowire axis strongly influences the transverse momentum modulation of the electron wave packet. Furthermore, using the Maxwell–Schrödinger numerical platform, we confirm the asymmetric transverse momentum modulation. This work opens a route toward optical control of the transverse momentum of low-energy electrons, with potential applications in electron wave packet shaping and coherent electron–light interactions.

# Results and discussion

In this work, we developed an ultrafast scanning electron microscope equipped with a laser-driven Schottky field-emission cathode to investigate the interaction of pulsed electrons with laser-induced near-fields of a silver nanowire (for more details for optimizing pulsed electrons, see the supplementary information S1). As demonstrated in figure 1(a) ultraviolet (UV) laser pulses with 268 nm center wavelength, the temporal broadening of 30 fs, and 97Mhz repetition rate illuminate the Schottky emitter and generate electron pulses. Furthermore, laser pulses with 800 nm center wavelength, the temporal broadening of 30 fs, and the same repetition rate as the UV pulses (Figure S2) are directed into the SEM chamber and excite the silver nanowire at an oblique incidence angle of $55°$. The electron source was operated at the filament current of $2.1\ \mathrm{A}$, a suppressor voltage of $-500\ \mathrm{V}$, an extractor voltage of $509\ \mathrm{V}$, and a condenser-lens voltage of $585\ \mathrm{V}$. Under these operating conditions, continuous field emission electrons were suppressed, and only photoemitted electrons reached the sample. The 10 keV electron pulses were then focused onto the sample plane, which placed 10 mm below the pole piece. The final aperture positioned at the end of the pole piece was chosen as 50 μm, which limited the beam divergence, resulting a beam probe size of 34.54 nm at the focus, and angular spread of 4 mrad on the Timepix3 detector mounted 12.5 cm below the sample holder (Figure 1(b) left panel).

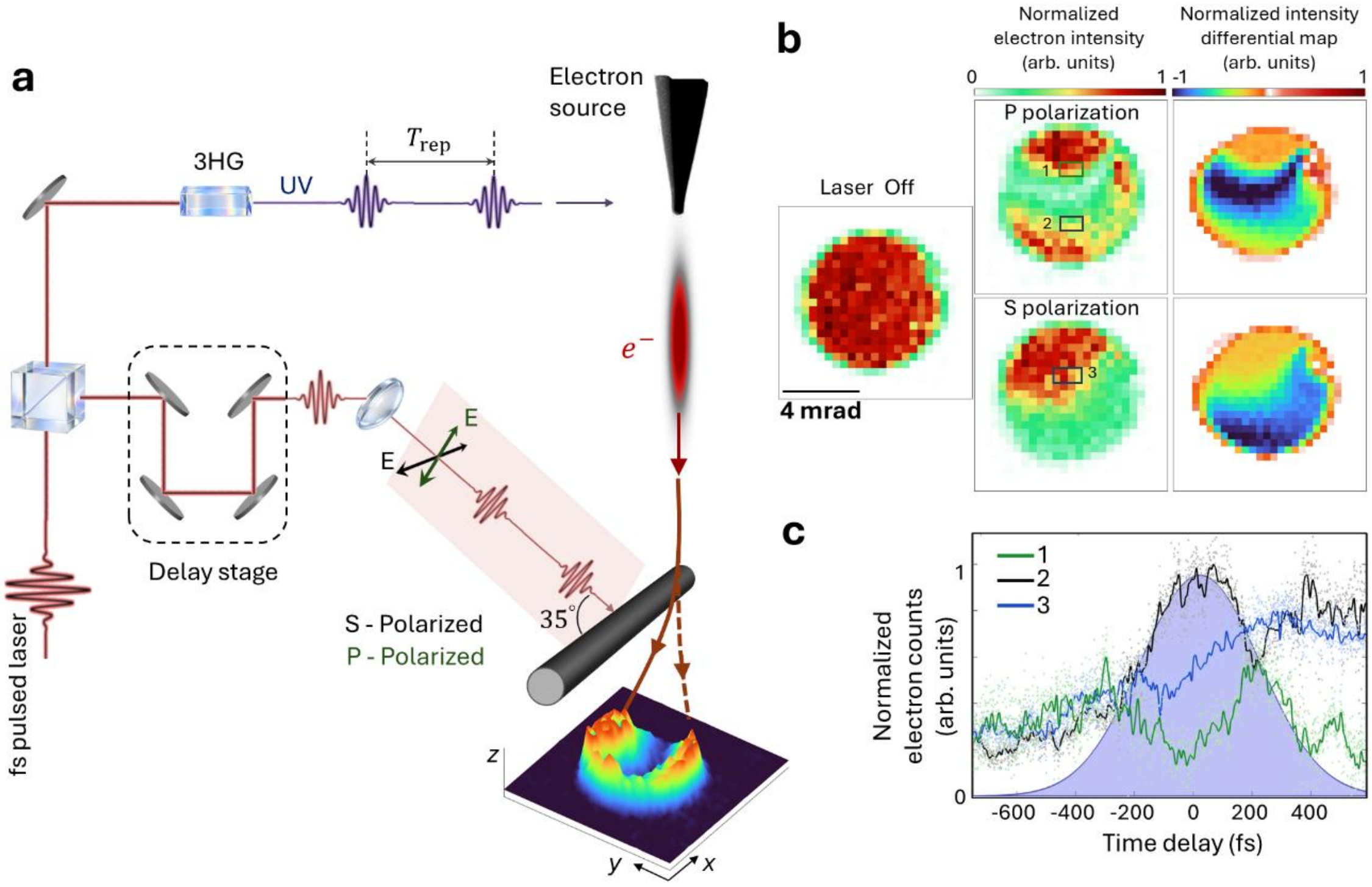

**Figure 1. Ultrafast scanning electron microscopy of laser-induced silver nanowire.** (a) Schematic of the laser-driven Schottky field-emission source and optical-pump electron-probe setup for investigating the interaction of pulsed electrons with the laser-induced optical near-field of a silver nanowire. (b) Angular distribution of the photoemitted electron beam recorded with the Timepix3 detector without laser excitation, together with normalized electron intensity maps and corresponding differential maps (laser on − laser off) under p- and p-polarized laser excitation at zero pump–probe delay time ($\Delta t = 0$). (c) Normalized electron counts of the selected regions indicated in (b) as a function of pump–probe delay. The measured cross-correlation has a full width at half maximum (FWHM) of 475 fs, reflecting the combined temporal response of the laser and electron pulses and the optical near-field.

The recorded transversal electron wave packets demonstrate a significant sensitivity to the polarization of the exciting laser fields (Figure 1(b)) when the electron probe is positioned near to the nanowire (Figure 1(a)). Without laser excitation, the electron distribution remains homogeneous, even when the electron passes by the silver nanowire in an aloof geometry at a distance of approximately 50 nm from the surface of the nanowire. However, under laser excitation, the intensity maps and the corresponding differential maps at the zero delay between the electron and optical pulses arriving at the sample ($\Delta t = 0$) differ for p- and s-polarized excitations. These differences arise from the spatial profile of the excited plasmonic near-fields and their orientation with respect to the electron trajectory. The orientation of the incident electric field relative to the wire controls the near-field distribution and polarization (Supplementary figure S5). Indeed, as we show below, a dipole-like field distribution excited by the incident p-polarized light, significantly alters the transversal distribution of the electron beam, whereas the electron beam becomes less insensitive to the s-polarized light excitation.

The final transverse momentum distribution of electron is controlled by the strength, spatial profile, and temporal oscillation of the transverse forces experienced by electrons along their trajectories. With p-polarized induced near-field, the intensity is depleted around zero deflection angle and enhanced at positive and negative angles (Figure 1(b) up) along the $y$ axis. To understand the origin of the interaction, three-dimensional finite-difference time-domain (FDTD) simulations has been used (Supplementary figure S5). The simulations reveal quiver motion of the electric-field vectors within one oscillation cycle (2.67 fs for 800nm nanowire). Due to the strong inhomogeneity in the near-field distribution and polarization, different parts of the electron wave packet experience variant time-dependent Lorentz forces, leading to the bending geometry particularly observed for the depleted region. Moreover, for the p-polarised laser excitation, the induced near-field at electron probe position is mainly linearly polarised along the $y$ axis (Figure S5 (c)). Therefore, the plasmonic near-field imparts momentum along $y$ direction, perpendicular to the initial electron propagation direction. This transverse recoil redistributes the transmitted electron intensity relative to the laser-off distribution, producing two maxima in the angular map at positive and negative scattering angles.

In contrast, s-polarized induced near-field deflects electrons to one side only (Figure 1(b) down). The enhanced $E_x$, and $E_y$ fields (Figure S5) and the phase difference between them, partially caused by the reflection from the end of the wire, results in an elliptical polarisation, where the orientation of the polarisation ellipse and the direction of its rotation varies in a plane perpendicular to electron propagation.

The temporal distributions of the transmitted electrons demonstrate moreover a significant sensitivity to the experienced transversal recoil (Figure 1(c)). Under p-polarized laser excitation, the regions 1 and 2 located above and below the depleted band (depleted band: $-1.1 < \theta_y < 1.1$ mrad), show opposite trends within the temporal overlap interval for arriving electron and optical pulses. Region 2 rises and region 1 drops during this interval, and both follow a Gaussian-like broadening feature (purple Gaussian, FWHM ≈ 475 fs), which corresponds to the electron wave packet broadening. This anticorrelated behaviour means electrons are redistributed between the two regions rather than gained or lost. We attribute it to the transverse recoil described above. Under p-polarized laser excitation, the dominant near-field component $E_y$, perpendicular to the nanowire axis, gives the electrons a transverse momentum kick. This kick shifts part of the population out of region 1 and into region 2. Because the recoil only happens while the optical and electron pulses overlap, the signal disappears once the pulses no longer overlap. Moreover, the electron signal is completely depleted in the middle region of the transmitted electron pattern, highlighting the concomitant presence of a diffraction-like pattern rather than a single drift. In contrast, region 3 under s-polarized laser excitation rises slowly and steadily for positive delays. This points to a longer-lived process, such as a drift caused by the accumulated charges in the wire, rather than a field-driven momentum transfer.

We furthermore recorded bright-field scanning transmission electron microscopy (STEM) images of a free-standing silver nanowire using both photoemission (PE) and field-emission (FE) electron beams (Figures 2(a) and 2(b), respectively). The magnified image in figure 2(a) illustrates the spatial resolution achieved with the focused photoemitted electron beam. To characterize the beam probe size, we compare the normalized intensity profiles extracted along line $d$ across the nanowire, as shown in figure 2(c). The edge width (35–65% of the dip depth [41]) is 14.4 nm for the FE beam and 37.4 nm for the PE beam. Since the FE edge profile is limited by the nanowire geometry, we attribute the additional broadening of the PE profile to the larger probe size. Hence, subtracting the FE contribution in quadrature yields 34.54 nm for the photoemitted electron pulses. These measurements indicate that the photoemitted electron probe has a spatial extent comparable to the characteristic decay length of the laser-induced optical near-field (≈ 144 nm, Supplementary section 4). Consequently, electrons at different positions within the probe experience different near-field amplitudes and orientations (paths through stronger field regions accumulate larger transverse momentum than those in weaker field regions).

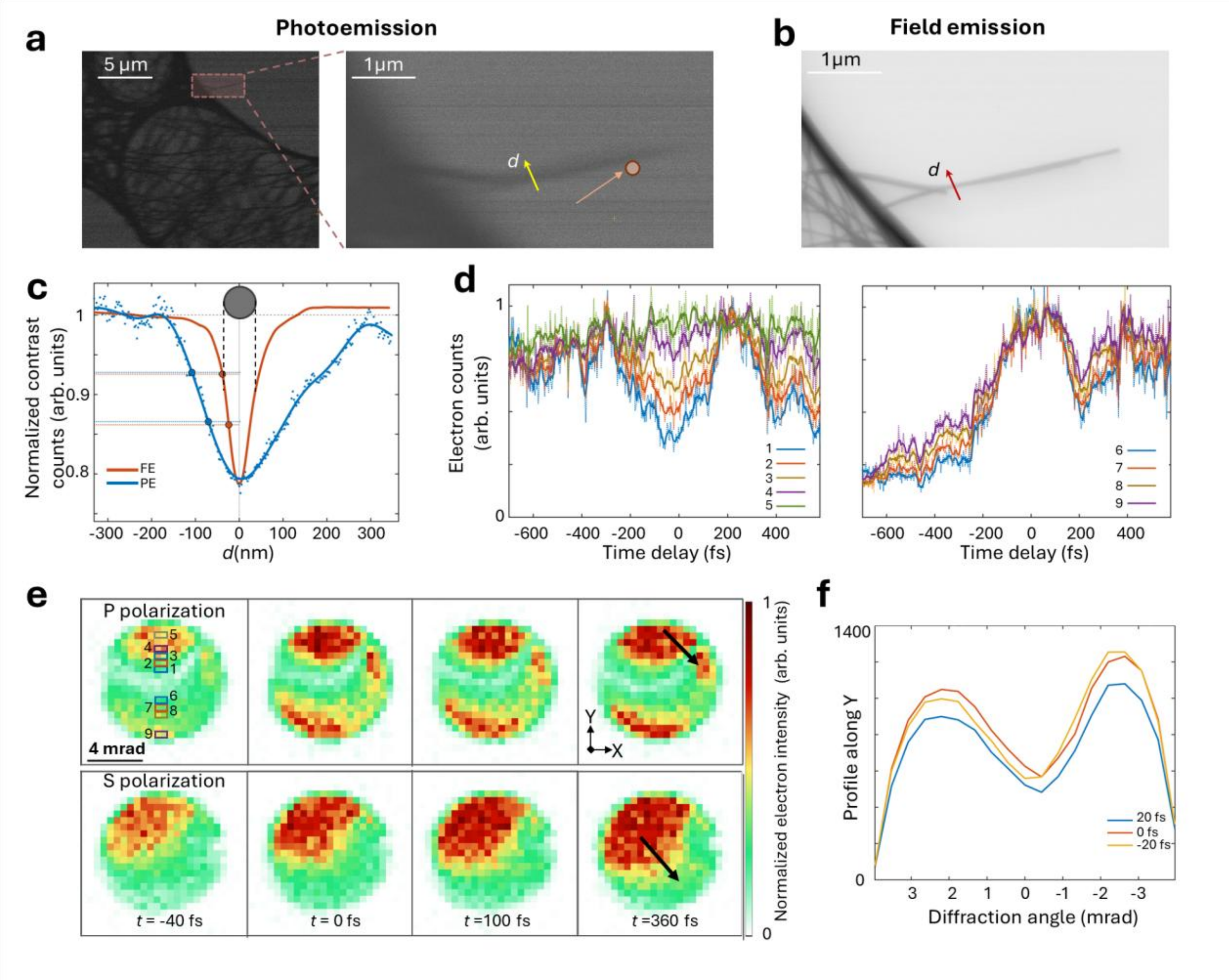

**Figure 2. Near-field-induced transverse recoil of the photoemitted electron beam.** (a) Bright-field STEM image of silver nanowires on a holey carbon grid, recorded using the photoemitted (PE) electron beam, and the magnified view of the marked region containing a free-standing nanowire. (b) Bright-field STEM image of the same region recorded using the continuous field-emitted (FE) electron beam. (c) Normalized bright-field intensity profiles along the line $d$ indicated in (a) and (b). The edge width is defined as the distance over which the intensity drops from 65% to 35% of the dip depth. (d) Transmitted electron counts as a function of time delay between pump and probe, integrated over the coloured regions marked in (e). (e) Angular distributions of the transmitted PE beam recorded under p- and s-polarized laser excitation at different pump–probe delays, with the electron probe positioned as indicated in the inset of (a). (f) Angular profiles of the transmitted electrons along $y$ axis, integrated over $x$, under p-polarized laser excitation at pump–probe delays of −20, 0 and +20 fs.

The normalized intensity maps of the transmitted electrons at different pump–probe delays under p- and s-polarized laser excitation, when electron position is fixed at 500 nm distances from the tip of the nanowire (orange circle in figure 2(a)), illustrates the dynamics of the drift and recoil processes (Figure 2(e)). In both cases, the field component along the wire axis launches surface plasmon polaritons (SPPs) that propagate along the wire and reflect at its ends, forming a Fabry–Pérot-like standing wave (Supplementary Movie-2). with p-polarized laser excitation, the field also drives a localized dipolar plasmon in the plane perpendicular to the wire axis. Therefore, the superposition of the oscillating dipolar-field with the propagating SPP produces a strong transverse $E_y$ along the wire, which deflects the electrons along *y* axis. For the s-polarized excitation, the incident electric field lies in the *x–z* plane. It mainly drives a charge accumulation at the wire end, which leads to an in-plane dipolar excitation at the wire end (Supplementary Movie-2). Therefore, electrons interacting with the in-plane dipole near to the wire end experience a significant recoil along the x axis, as mapped in the transmitted electron count intensity (Supplementary figure S6).

Modal dispersion calculations (Supplementary figure S7) demonstrate, the only bound plasmonic mode supported by the nanowire at the excitation energy of $1.55\ \mathrm{eV}$ ($800\ \mathrm{nm}$) is propagating SPP mode with the electric-field components lying perpendicular and parallel to the wire symmetry axis, and zero azimuthal degree of freedom [43]. This SPP mode has a wavevector along the wire axis of $k_x = 10.48\ \mathrm{\mu m}^{-1}$, an effective mode index of $n_{eff} \approx 1.335$ and an SPP wavelength of $\lambda_{SPP} = 599\ \mathrm{nm}$. Its field decays away from the nanowire surface within ≈ 144 nm. The SPP propagates along the wire with a group velocity of $v_g \approx 0.61c$; for the 3.4 μm long nanowire, the reflected SPP forms a Fabry–Pérot-like standing wave [44] with a round-trip time of ≈ 37 fs (Supplementary-Movie 2). The reflected SPPs might lead to additional time-dependent recoils apparent as fluctuations in the envelope of the transmitted electron signal resolved at selected areas on the detector, within the interval of -80 fs to +80 fs (Figure 1(d)).

When 30 fs laser pulse is exciting the nanowire (Supplementary Movie 3) the near-field is lunched on rising edge of the laser pulse and remains visible $\approx 80\ \mathrm{fs}$ after its maximum. The strongest interaction between the electron wave packet and the near field happens at the zero-delay time between the electron and the light pulse. However before and after, a fraction of the longer electron pulse still overlaps with the near-fields. As the delay changes, both the field strength and its phase, experienced by the electrons vary, giving rise to the delay-dependent intensity redistribution in figure 2(e). Under p-polarized laser excitation, the depletion of the upper part of the map is accompanied by an enhancement in the lower part, resulting in an asymmetric angular distribution. With increasing delay, the distribution approaches its initial profile, although a localized intensity variation remains visible even at $\Delta t = 360$ fs; the reason for this will be discussed below.

The angular profile of the transmitted electrons along the *y*-direction, integrated over the *x* axis, under p-polarized laser excitation at different delay times exhibits momentum recoil with two maxima near $\theta_y = \pm 2.3\ \mathrm{mrad}$, corresponding to transverse momenta of approximately $\pm 152\ \hbar k_{ph}$, where $k_{ph}$ is the free-space photon wavevector, separated by a minimum at the middle of the map (figure 2(f)). As the delay is varied, the relative populations of the two maxima change. The near-field therefore redistributes recoiled electrons among transverse momentum states and reshapes the angular distribution, rather than deflecting whole electron pulse. Moreover, the classical Lorentz-force calculation [42] shows 2.3 mrad deflection angle along the *y* axis when the peak transverse electric field acts over 288 nm (Supplementary section S.5).

Under s-polarized laser excitation, the transmitted electron distribution evolves differently. Starting from a negative delay ($\Delta t = -40\ \mathrm{fs}$), the intensity is concentrated in the upper-left part of the map, which highlights a significant directional drift rather than a diffraction-like feature experienced under p-polarized excitation. Indeed, the polarization map of the near-field demonstrate a complex polarization patten resulting in transverse recoils in varying different direction, which is averaged out within an oscillating cycle of the near-field (Supplementary figure S5). Furthermore, the time-structure of the transmitted electron signal under s-polarization displays a significantly longer dynamics compared to the field-originated recoil observed when exciting with p-polarization. In fact, even the dynamics for p-polarized light (figure 2(d)) is composed of two competing short-time and long-time features. At the longer delay of $\Delta t = 360\ \mathrm{fs}$, a second feature arises. This time delay is significantly longer than the near-field mediated recoil dynamics of SPPs. Moreover, the directional structure of the drift experienced by the electron highlights an attractive force towards the wire, which might be due to the positive image charges remained in the silver nanowire. In fact, upon interaction with the laser pulse, the photoemission process can occur [40]. The photoemission process is not dependent on the polarization of the incident laser, and leads to the formation of the image charge in the nanowire. It has been shown that the recoil experienced by extremely slow electron beams (lower than 100 eV in kinetic energy) are sensitive to the photoemission process rather than the near-field dynamics. However, electrons at the center kinetic energy of 10 keV demonstrate a much stronger sensitivity to the near-field rather than the photoemission process.

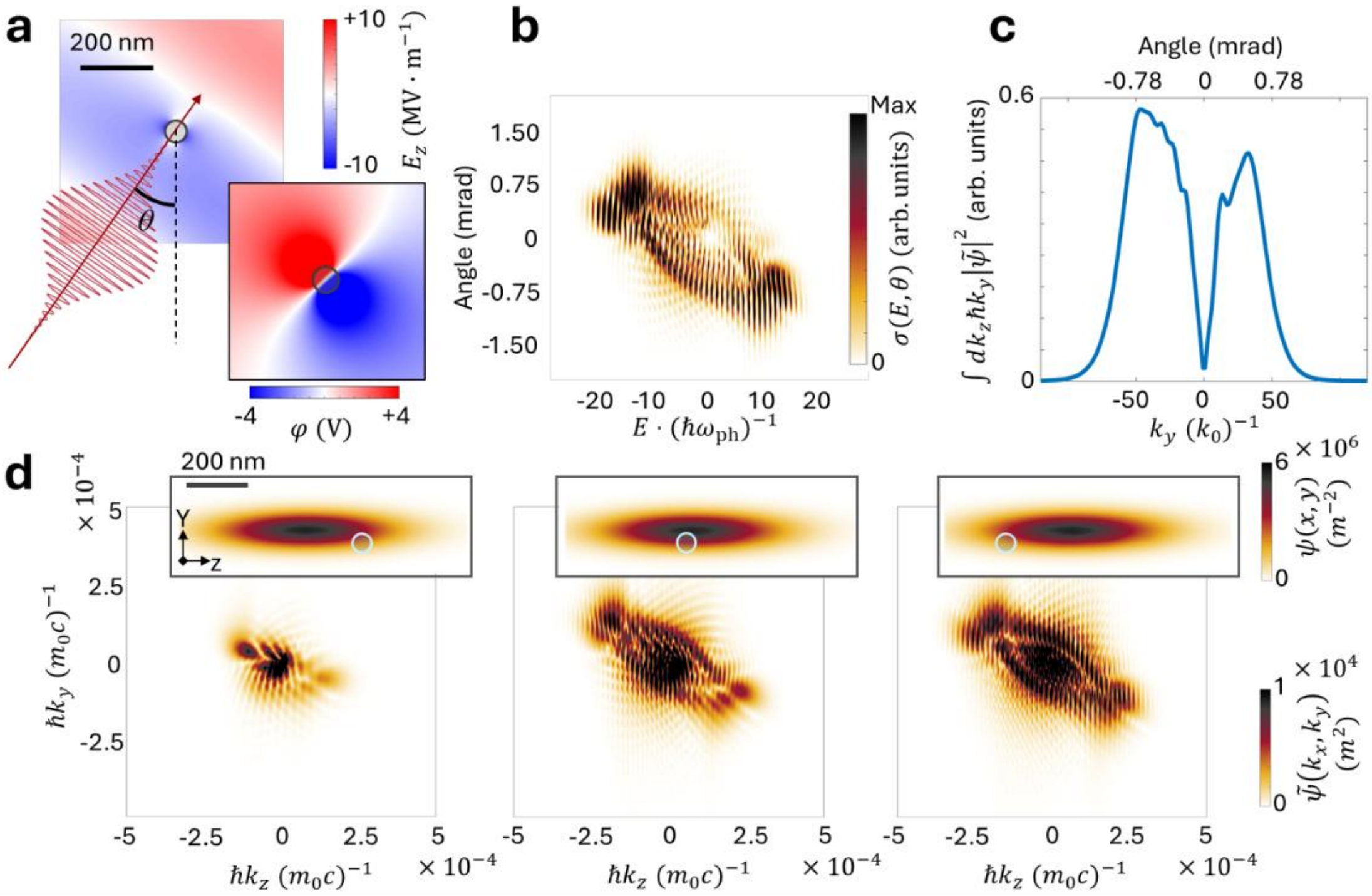

**Figure 3. Simulated transverse electron recoil induced by the optical near-fields of a silver nanowire.** (a) Spatial distributions of the amplitude of the *z*-component of the electric field and the scalar potential across the nanowire cross-section under oblique laser excitation. (b) Inelastic scattering cross-section map of the electron wave packet after its interaction with the laser-induced optical near-field. (c) Final distribution of transversal electron distribution, illustrating the resulting electron recoil. (d) Real-space and momentum-space amplitudes of the electron wave packet at selected time steps, showing its longitudinal and transverse modulation dynamics during interaction with the plasmonic near-fields. The laser pulse has a field amplitude of $E_0 = 0.12 \text{ GV m}^{-1}$, a wavelength of $\lambda = 800 \text{ nm}$, and a pulse duration of $\tau = 30 \text{ fs}$ (FWHM). The electron wave packet has an initial kinetic energy of 10 keV, with FWHM longitudinal and transverse broadenings of 460 nm and 77 nm, respectively.

First-principles Maxwell–Schrödinger simulations [16] showed that a slow electron interacting with a localized plasmonic near-field undergoes both quantum photon absorption and emission, which produce an energy comb spaced by $\hbar\omega$, and a Kapitza-Dirac like diffraction, due to the resonating behaviour of the localized plasmons. This modulates the wave packet in the transverse direction. We employ this solver (Supplementary Section 6) to better understand the dynamics of the interactions between electron wave packet and the plasmonic near-fields. As demonstrated in figure 3(a) the spatial distribution of the electric-field component along the electron propagation direction and its scalar potential under oblique p-polarized laser excitation is nonuniform from the electron rest frame view. This asymmetric, localized dipolar field exerts an oscillating potential to the electron wave packet, which results on asymmetric longitudinal and transverse momentum modulation. A 10 keV electron propagating with a velocity of $v = 0.195c$, travel $156 \text{ nm}$ during one oscillation cycle of the near-field ($2.67$ fs). The angle-resolved inelastic scattering cross-section (Figure. 3(b)) shows that this oscillating near-field enables coherent energy exchange, populating electron energy-gain/loss channels whereas in the transverse direction, the electron wave packet is modulated within a broad momentum range. The differential scattering cross-section at 0 fs between pump–probe beams (Figure 3(c)) shows an electron wave packet with 460 nm spatial broadening, experiences maximum scattering angles at $-0.78$ mrad and $+0.78$ mrad. When the time dynamics of the interactions (Figure 3(d)) demonstrates the electron wave packet shaping in real and momentum space. As the electron enters the obliquely excited region, the oscillating dipolar near-field exerts force on the electron beam, leading to an experienced wigging motion along both longitudinal and transverse directions [45]. Therefore, momentum ladder of higher and lower orders is populating along both longitudinal and transverse directions. After the interaction is done, these momentum states are asymmetrically populated. The integrated scattering cross section along the longitudinal direction corresponds to our experimentally-observed recoil structure. It is worth mentioning that the two-dimensional simulations include only the localized dipolar field, hence the effect of propagating SPPs is lacking from these simulations. The smaller deflection angles observed in our theory compared to the experiment is due to the significantly longer temporal broadening of the electron beams in experiments. Such broad electron beams cannot be appropriately modelled with our numerical method, due an impractical size it imposes on the simulation domain.

In summary, we used USEM to study the effect of laser polarization and its illumination direction on controlling the transverse recoil of electrons near a free-standing silver nanowire. We demonstrated that the near field induced by p-polarized laser pulses imparts transverse momentum to the electrons. We observed this recoil as electron deflections of up to 2.3 mrad perpendicular to the nanowire axis, corresponding to a transverse electron momentum of approximately 152 times the free-space momentum of an 800 nm photon. Whereas with s-polarized excitation, we observed a one-sided, diagonal redistribution of electrons on the detector. Our FDTD simulations indicate that both a localized dipolar field and a standing wave formed by surface plasmon polaritons contribute to the transverse near-field experienced by the electrons. Maxwell–Schrödinger simulations furthermore show that, during the few-femtosecond interaction, the spatially asymmetric, oscillating dipolar-field populate results on the transvers electron recoil. The near-filed-mediated Kapitza-Dirac effect observed here requires an electrons transverse initial broadening that is at the order of the evanescent tails of the dipolar near-field in addition the diffraction orders are specified by the lateral momentum of the dipolar near-field distribution rather than the wavenumbers of the light in free-space. These aspects both lead to more pounced diffraction effects compared to the free-space Kapitza-Dirac phenomena. Using smaller probe and improved spatial resolution would allow us further to map the recoil varies along the wire and with pump–probe delay. Our results show that transverse electron modulation at the nanoscale has a potential application in coherent electron beam control, spectroscopy, and quantum information and opened new possibilities for chromatic-aberration correction [46] using shaped laser fields [47].

## Acknowledgements

This project received funding from the Volkswagen Foundation (Momentum Grant, no. 9D293), European Research Council (ERC Consolidator Grant UltraSpecT with no. 101170341; ERC Proof-of-Concept Grant UltraCoherentCL with no. 101157312) and from Deutsche Forschungsgemeinschaft (Grant no. 554905035 and 447330010).

# Supporting Information:

# Polarization-controlled transverse electron scattering in optical near fields

Paul Bittorf[1,ƚ], Fatemeh Chahsouri[1,2,ƚ *], Mitja Funk[1], Nahid Talebi[1,2*]

*[1]Institute of Experimental and Applied Physics, Kiel University, Kiel, Germany*

*[2]Kiel Nano, Surface, and Interface Science, KiNSIS, Kiel, Germany*

[ƚ] Paul Bittorf and Fatemeh Chahshouri contributed equally to this work.

*Email:* talebi@physik.uni-kiel.de, chahshouri@physik.uni-kiel.de

## Outline

1- Laser-driven Schottky field-emission source
2- Laser-induced near-field around a silver nanowire
3- Near-field-induced electron recoil at the silver nanowire tip
4- Plasmonic eigenmodes of the silver nanowire
5- Classical electron deflection
6- Two-dimensional Maxwell–Schrödinger solver

## 1. Laser-driven Schottky field-emission source

Pump-probe measurements inside electron microscopes require ultrashort electron pulses to resolve the optical dynamics. With nanotip emitters, photoemission can be confined to a small region at the tip apex of the cathode [1], providing a source of spatially coherent electron pulses. In this scheme, the voltages of the suppressor and extractor electrodes control the photoelectron emission [1]. By optimizing the laser configuration and gun electrode voltages in a transmission electron microscope, electron pulses with a duration of 200 fs and an energy width of 0.6 eV can be generated and focused to a sub-nanometre spot [2]. A laser-driven cold-field emitter can also produce 220 fs electron pulses with an energy width of 360 meV that can be focused to a 2 Å spot [3]. Laser-driven nanotip sources have also been used for pump-probe measurements inside scanning electron microscopy (SEM), where the pulse duration depends on the electron beam energy. Charge per pulse, energy spread, and pulse duration can be controlled [4] through the extractor and suppressor voltages and the condenser-lens setting. For a laser-driven Schottky emitter, it has been reported that the pulse duration increases with decreasing beam energy and within fixed settings, it increased from 0.5 ps at 30 keV to 2.7 ps at 5.5 keV [5]. Using this approach, we characterize a laser-driven ZrO/W(100) Schottky emitter by investigating how the position of the laser spot on the emitter, the extractor voltage, and the condenser-lens setting influence the photoemitted electron current and its spatial profile on the detector (Figure S1).

The experiments were performed using Thermo Fisher Scientific Quattro S scanning electron microscope equipped with a Schottky field-emission source. Femtosecond electron pulses were generated by illuminating the ZrO/W(100) cathode with ultraviolet (UV) laser pulses at a central wavelength of 268 nm, obtained through third-harmonic generation of a Ti:sapphire femtosecond laser operating at a central wavelength of 800 nm and a repetition rate of 97 MHz. Figure S1(a) shows how the spatial profile of the electron beam changes as the position of the focused laser pulse is raster-scanned across the emitter. The electron source was operated with a filament current of 2.1 A, a suppressor voltage of −500 V, an extractor voltage of 525 V. The 15 keV electron pulses were focused onto the sample plane which was placed 10 mm below the pole piece, using a 1 mm objective aperture. With the focus at the tip apex and condenser lens voltage of $U_C$ = 625 V, the emission pattern is a round, nearly homogeneous disc. This is consistent with emission coming mainly from the tip apex. Moving the focus by up to ±25 µm along *x*, or along *y* toward the shank, reduces the signal and shrinks and shifts the pattern. At $U_C$ = 630 V, the pattern is already off-centre at the optimum focus, so the imaged source is very sensitive to the gun and lens settings, given that the condenser lens controls the position of the beam crossover relative to the sample [4]. Herein using user interface software of the SEM by sweeping the source tilt we can shift the electron profile on the detector.

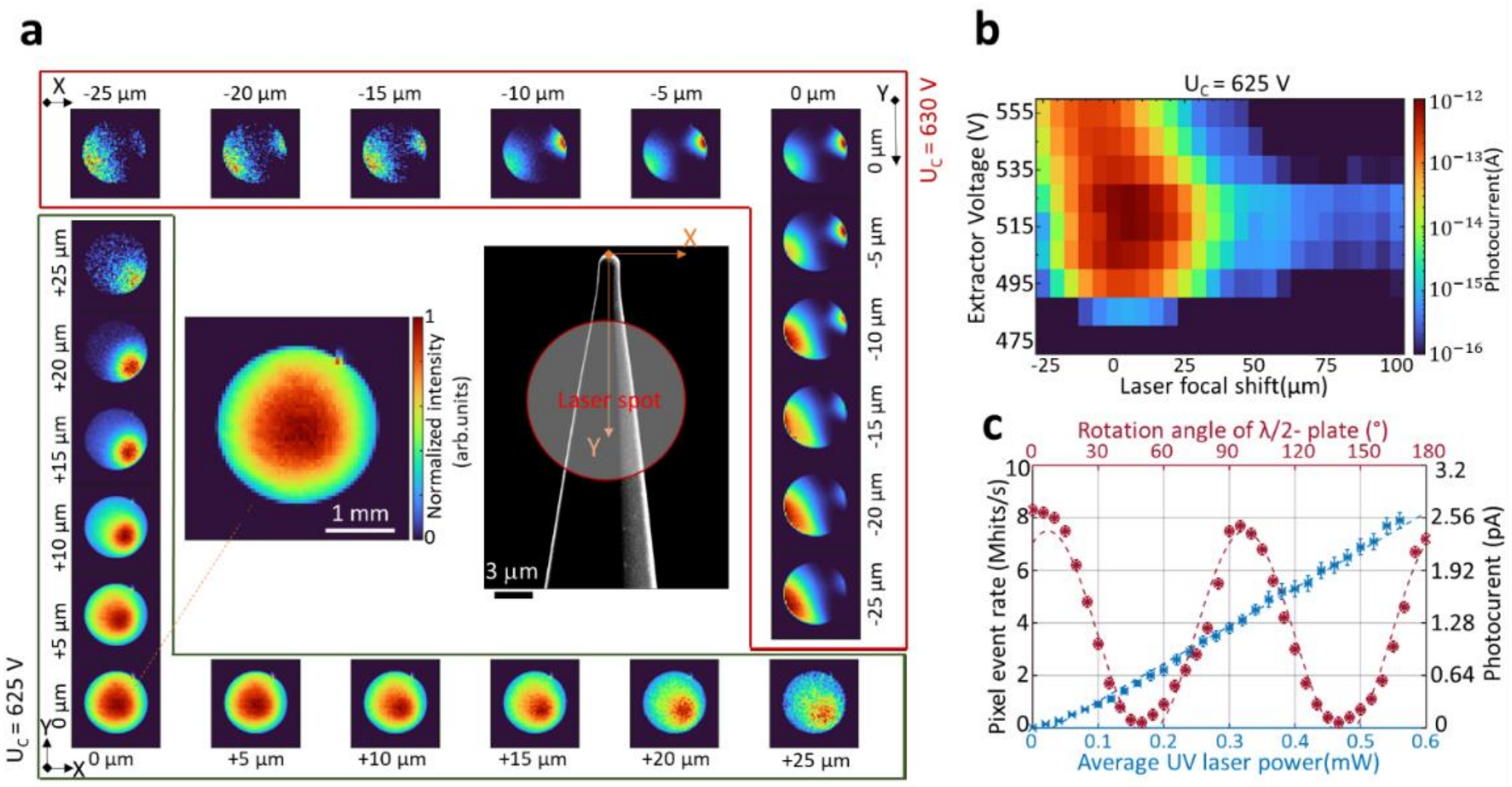

**Figure S.1. Characterization of laser-driven Schottky field-emission source.** (a) SEM image of the Schottky emitter and maps of the photoemitted electron signal recorded by raster-scanning the laser focus across the emitter ($x$ and $y$) at different condenser-lens settings. (b) Photoemitted electron signal as a function of extractor voltage and laser focus position along the tip axis ($y$). (c) Emission current as a function of incident laser power and its polarizations.

The extractor voltage and the position of the laser focus along the tip axis (*y*) furthermore control the photoemitted electron current (Figure S1(b)). At 525 V, the photocurrent is highest when the laser is focused near the tip apex. However, by decreasing the extractor voltage to 495 V, the electron current drops by several orders of magnitude. At intermediate extractor voltages, a weak current is detected when the laser focus is moved up to 100 µm along the shaft. We attribute this signal to photoemission from the tip shaft. At extractor voltages of 535 V and above, this contribution is no longer detectable at a condenser-lens voltage of 625 V. Supplementary Movie. 1 furthermore, demonstrate the stability of the free-space electron beam recorded at 25 minutes.

The electron current detected by the event-based detector rise linearly with the intensity of the UV laser power where at 0.6 mW, 2.5 pA (Figure S1(c)) current has been achieved. This behaviour confirms single-photon photoemission, where the two-photon process would have quadratic power dependence [1]. As the half-wave plate positioned on the laser excitation path is rotated, the photocurrent follows a $\cos^2$ dependence on the angle between the laser polarization and the tip axis and is completely suppressed for perpendicular polarization with respect to the tip symmetry axis. This behaviour indicates that photoemission process is driven by the optical field excited at the tip apex, which is enhanced when the tip is excited with a polarization aligned parallel to the axis.

Furthermore, by keeping the suppressor and extractor voltages fixed and varying only the condenser-lens voltage, we observed a change in both the shape of the electron beam pattern and its intensity across the detector (Figure S2(a)). At $U_C$ =655V, most of the electron intensity was concentrated in a narrow, elongated central region. When $U_C$ was reduced to 645 V, the intensity spread over a larger area, with a bright band extending across the lower-left side of the pattern. Upon further reducing to 630 V, two bright regions became visible on opposite sides of the pattern, labelled I on the lower left and II on the upper right.

To examine these two regions separately, we kept $U_C$ fixed at 630 V and adjusted the source tilt to select first region I and then region II (Figure S2(b)). At region I, the electron intensity was distributed over a broad, nearly circular spot with a maximum near its centre. For region II, the intensity was confined to a smaller spot with a lower peak intensity, as indicated by the different intensity scales. These two different spots are attributed to the electron emission from the tip apex and the tip shaft.

By adjusting the cavity conditions of the mode-locked Ti:sapphire laser, we controlled the central wavelength of the fundamental mode and broadened its spectral bandwidth from 29 to 42 nm (FWHM) [Figure S2(c)], hence shorten the laser pulse duration. To generate the UV pulses, we first frequency-doubled the fundamental pulse in a β-barium borate crystal to produce the second harmonic at 401 nm. We then overlapped the fundamental and second-harmonic pulses spatially and temporally in a second nonlinear crystal to generate the third harmonic at 268 nm by sum-frequency generation (Figure S2(d)). At a fundamental average power of 600 mW, we obtained 42 mW at the second harmonic and 600 µW at the third harmonic, corresponding to power conversion efficiencies of 7% and 0.1%, respectively.

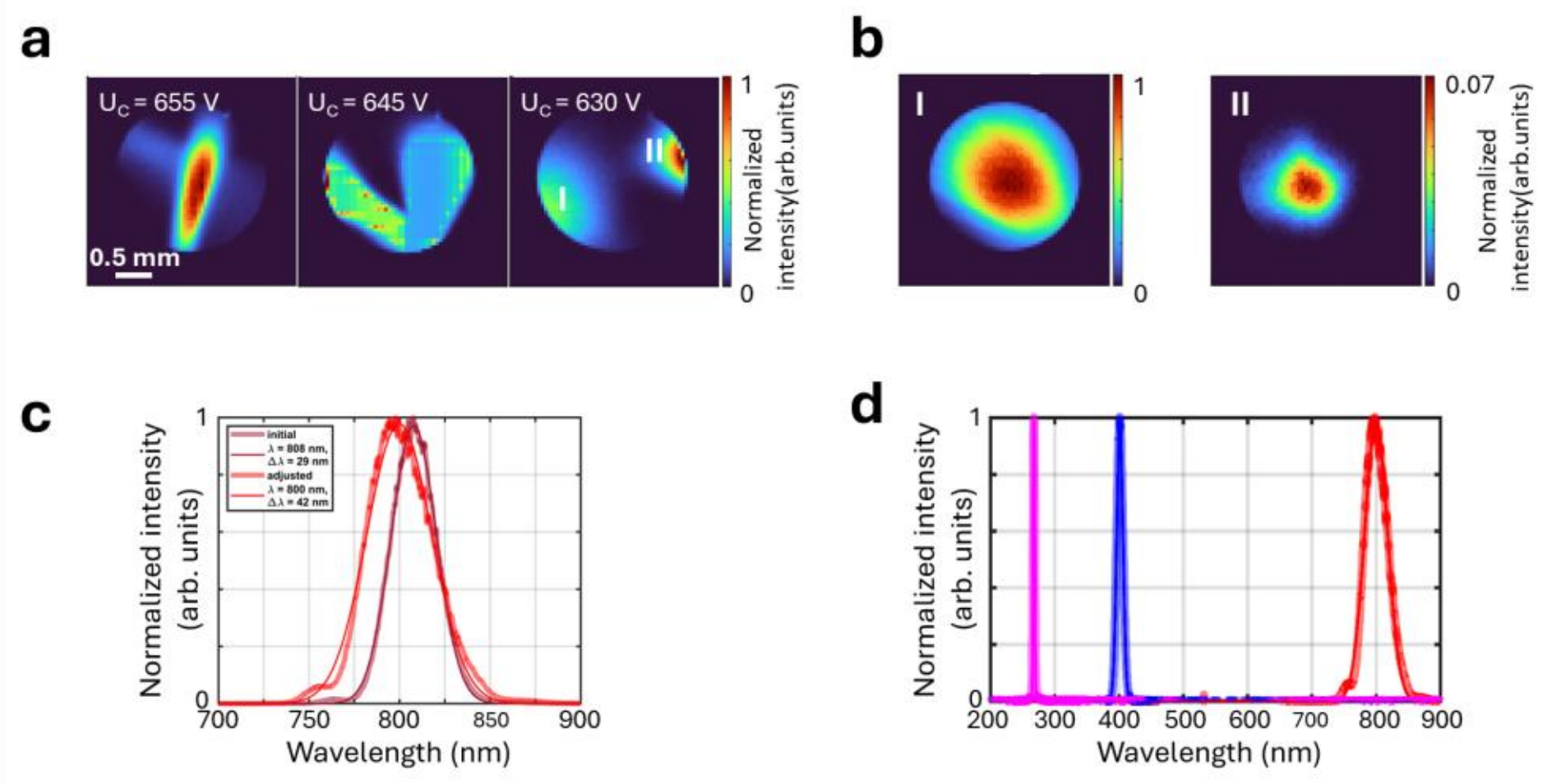

**Figure S2. Electron beam profiles and laser spectra.** (a) Electron intensity distributions recorded on the detector at condenser-lens voltages of 655, 645, and 630 V, with the suppressor and extractor voltages held fixed. (b) Beam profiles recorded at 630 V after adjusting the source tilt to select region I or II. (c) Spectrum of the mode-locked Ti:sapphire laser pulse controlled by laser cavity setting. (d) Normalized spectra of the fundamental (800 nm, red), second harmonic (401 nm, blue), and third harmonic (268 nm, magenta) laser pulses, recorded with the laser adjusted with fundamental pulse bandwidth of 42 nm (FWHM).

After characterising the electron beam, we used a 50 μm objective aperture for the pump-probe measurements when electron kinetic energy is 10 keV. With this aperture, at a suppressor voltage of −500 V, an extractor voltage of 509 V, and a condenser-lens voltage of 585 V we obtained a homogeneous electron beam profile on the detector. The smaller aperture reduced the angular spread of the transmitted electrons and improved the transverse spatial coherence of the beam. However, the transmitted electron current was approximately two orders of magnitude lower than that measured with the 1 mm aperture. Further reducing the objective aperture to 30 μm yielded a smaller probe size and lower beam divergence (Figure S3). We determined the probe size using the knife-edge method [6]. We scanned the pulsed electron probe across a sharp sample edge and recorded the transmitted electron intensity as a function of the probe position $d$ (Figure S3(b)). We then fitted the measured intensity to an error function,

$$I(d) = a\,\mathrm{erf}\left(\frac{d-d_0}{\sqrt{2}s}\right) + b \tag{S.1}$$

where $d_0$ is the fitted edge position and $s$ is the standard deviation of the Gaussian pulse along the scan direction, $a$ is the amplitude, and $b$ is the intensity at $d_0$. From the fit, the normalised intensity dropped from 65% to 35% over a distance of $\approx 29\ \mathrm{nm}$ (Figure S3(b). This assign the FWHM of the beam spot size. As shown in the inset of Figure S3(b), only a small fraction of the electrons reached the detector when the electron probe was located at −24 nm from the edge.

As already mentioned before, 800 nm fundamental laser pulse was used as the optical pump and directed toward the sample at an oblique incidence angle of 35° with respect to the sample plane. The pump pulses had an average power of 35 mW and a peak incident field amplitude of $E_0 \approx 0.09\ \mathrm{GV\ m^{-1}}$ at the sample. Then, a half wave plate has been used for changing polarization of the laser pulse from s to p-polarization and vice versa.

Silver nanowires were purchased from Sigma-Aldrich (product no. 807923), dispersed in ethanol at a concentration of 5 mg/mL. The suspension was diluted with isopropanol and subsequently drop-cast onto a holey carbon TEM grid. After drying, the sample was mounted inside the SEM chamber for electron-light interaction measurements.

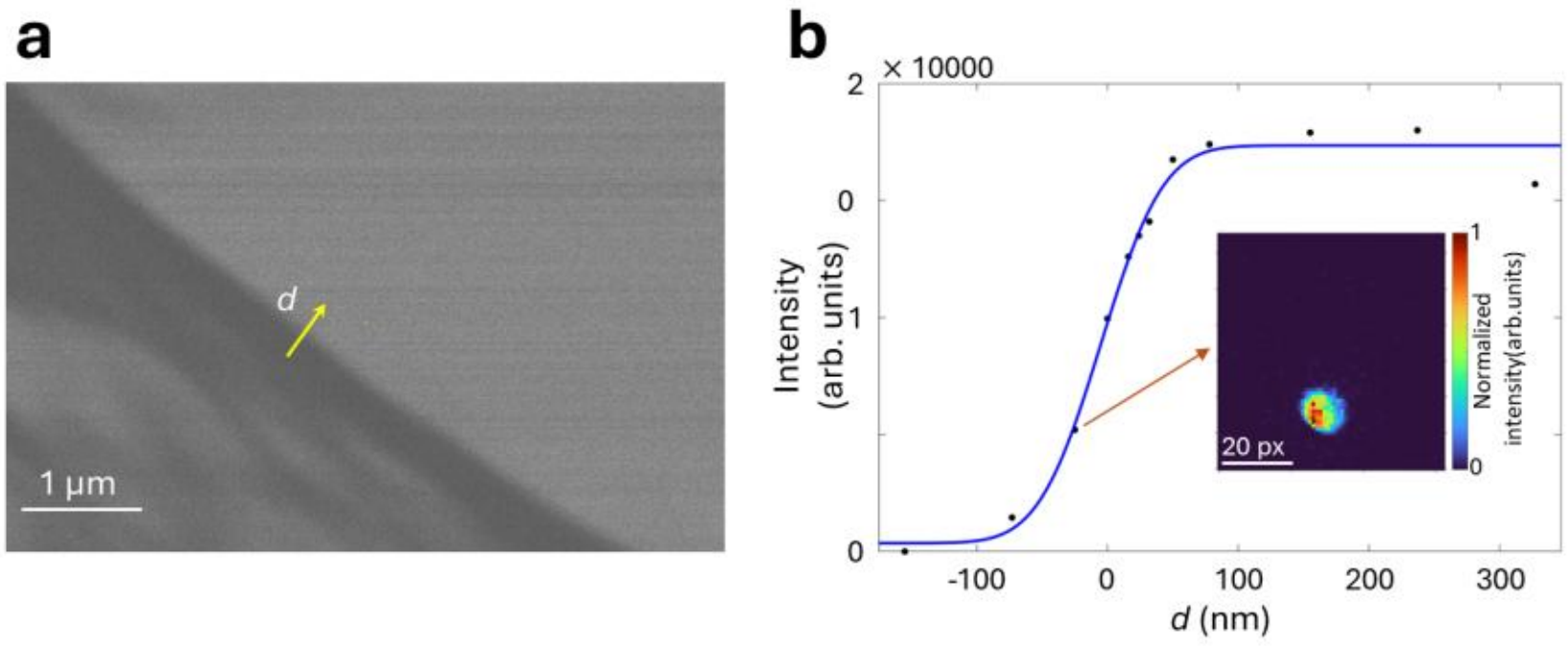

**Figure S3. Characterization of the spatial resolution of the pulsed electron probe.** (a) Bright-field STEM image of the sample. (b) Intensity of the transmitted electrons as a function of electron probe position along line $d$ demonstrated in panel (a), where the sample edge is defining the zero position. The inset shows the profile of the transmitted electrons when the probe electron is placed at −24 nm distance with respect to the edge.

Temporal synchronization between the optical pump and electron probe pulses was controlled using an optical delay stage in the laser path. The temporal overlap was initially established through reference cathodoluminescence measurements. During the pump-probe experiments, the delay stage was scanned over a distance of 0.2 mm at a translation speed of 0.5 μm/s. Where data sets have been recorded with Timepix3 detector with 100 ms exposure time.

Timepix3 detector (Cheetah) detector is an event-based detector, consisting of a 256 × 256 pixel array with a pixel pitch of 55 μm, and 1.6 ns time resolution. Th detector positioned 12.5 cm below the sample [7] holder. According to the manual of the electron detector, a 10 keV electron typically produces a hit in one or two pixels. To avoid counting the same electron twice, we used the flow-counting method developed by Kuttruff et al. [8] for the electron clustering in an event-based pixelated detector. We processed the pixel hits in order of arrival at the detector (Figure S4(a)). During clustering, we grouped hits that were close in position and arrival time and counted each cluster as a single electron event. Within this method each pixel hit, saved by its position and time of arrival, is compared with a buffer of recently formed clusters. The next count arriving to the detector, then is assigned to a cluster if it lies within the spatiotemporal distances $\epsilon_{\text{space}}$ and $\epsilon_{\text{time}}$, otherwise it starts a new cluster. For the datasets demonstrated in figure S4 (a), $\epsilon_{\text{space}}=1$ px (in pixels) and $\epsilon_{\text{time}}=100$ ns (in time) has been used for clustering. A sufficiently large buffer is therefore needed so that hits belonging to the same electron are not split into separate clusters. The number of clusters converges for buffer sizes $B \geq 6$ (Figure S4 (b)), and we used $B = 15$. As demonstrated in figures S4 (c), and (d) for electron in free space, clustering removes about 18% of the pixel hits, which originate from charge sharing between neighbouring events, while the shape of the beam spot is preserved.

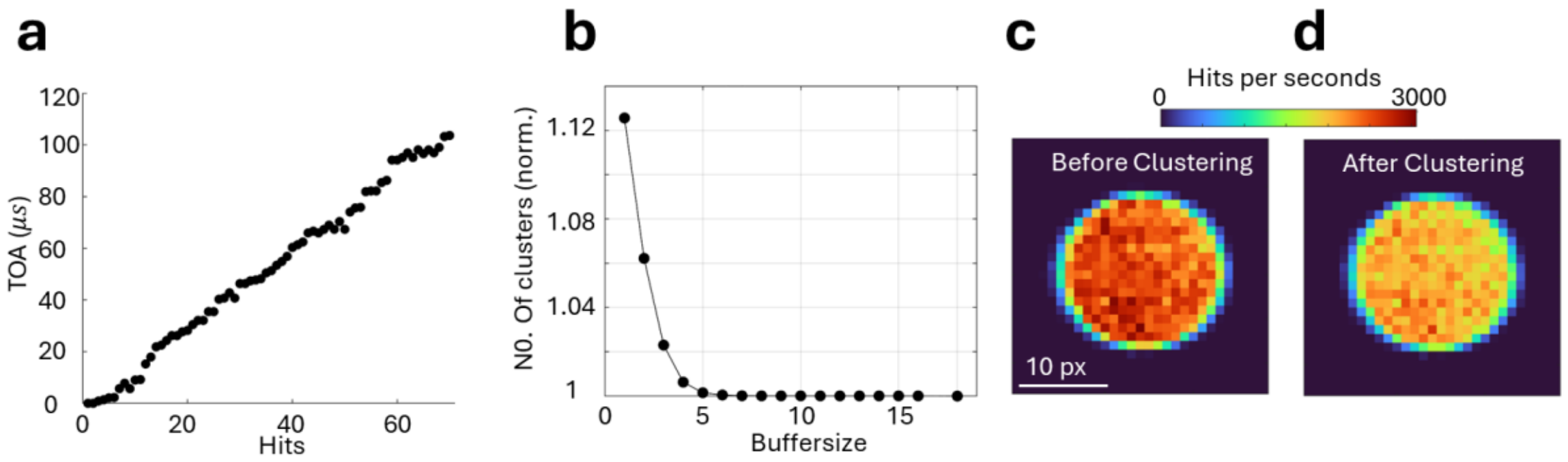

**Figure S.4. Clustering of events in a Timepix3 detector**. (a) Time of arrival of the first 70 hits in readout order. (b) Number of clusters versus buffer size. Beam spot (c) before and (d) after clustering. The colour scale shows count per pixel per second.

## 2. Laser-induced near-field around a silver nanowire

Time-domain simulations of the near-field dynamics were performed using a three-dimensional finite-difference time-domain (FDTD) MATLAB code [8,9], which solves Maxwell’s equations. The silver nanowire was modelled as a cylinder of radius 30 nm and length 3.4 μm oriented along the $x$-axis, where the dispersive permittivity of silver was modelled by a Drude model plus two critical-point functions [10,11]. The nanowire was excited by an obliquely incident Gaussian laser pulse with a wavelength of 800 nm, FWHM duration of 30 fs, a FWHM spatial broadening of 25 μm and a peak field amplitude of $10^8$ V m$^{-1}$. The propagation direction of the pulse encloses an angle of 55° with the $z$-axis, corresponding to the electron propagation direction, and 70° with the nanowire axis.

Figure S5(a, b) shows the three-dimensional map of the electric-field amplitude $|\vec{E}|$ around the nanowire, under p- and s-polarized laser excitation, respectively. This is better shown in Figure S5(c, d), where the polarization ellipses of the transverse field ($E_x$, $E_y$) at $\lambda$ = 800 nm are plotted on the $x$–$y$ plane at the electron impact position, 0–40 nm away from the nanowire surface. Each ellipse shows the path of the field vector over one optical cycle ($T$ = 2.67 fs, $\omega t$ = 0–360°), where red, blue and black ellipses rotate counter-clockwise, clockwise and are linearly polarized, respectively. Under p-polarized laser excitation (Figure S5 (c)), the transverse field remains almost linearly polarized and is oriented mainly along $y$, perpendicular to the nanowire axis. In this case, the field contains a strong $\mathrm{E}_y$ component that oscillates in phase with $E_x$, so only weak ellipticity appears. In contrast, under s-polarized laser excitation (Figure S5 (d)), $E_y$ arises from the nanowire response due to the reflection from the end of the wire. Indeed, s-polarized laser pulse induce both $E_x$ and $E_y$ field components near the nanowire surface. The phase difference between $E_x$, which is dominated by the incident field, and the nanowire- induced $\mathrm{E}_y$ makes the transverse field elliptically polarized, and both the rotation direction and the orientation of the ellipses change with the impact position along the nanowire and with the distance from its surface. Thus, although the incident light is linearly polarised in both cases, the polarisation of the induced near-field depends on the laser polarisation and its illumination direction. This behaviour is better visualized in Supplementary Movie. S2, which shows the oscillation of the $|E_x|$ and $|E_y|$ components in the $x$–$y$ plane over 10 optical cycles. For s-polarized laser excitation, $|E_x|$ is dominant on the illuminated side of the nanowire, while $|E_y|$ is localized at the nanowire surface (propagating surface plasmon polaritons). In contrary under p-polarized laser excitation, $|E_y|$ is dominant and concentrated along the nanowire surface, while $|E_x|$ remains weak. Therefore, depending on the laser polarization, electrons passing through the near field experience a transverse field with a different orientation, amplitude and phase.

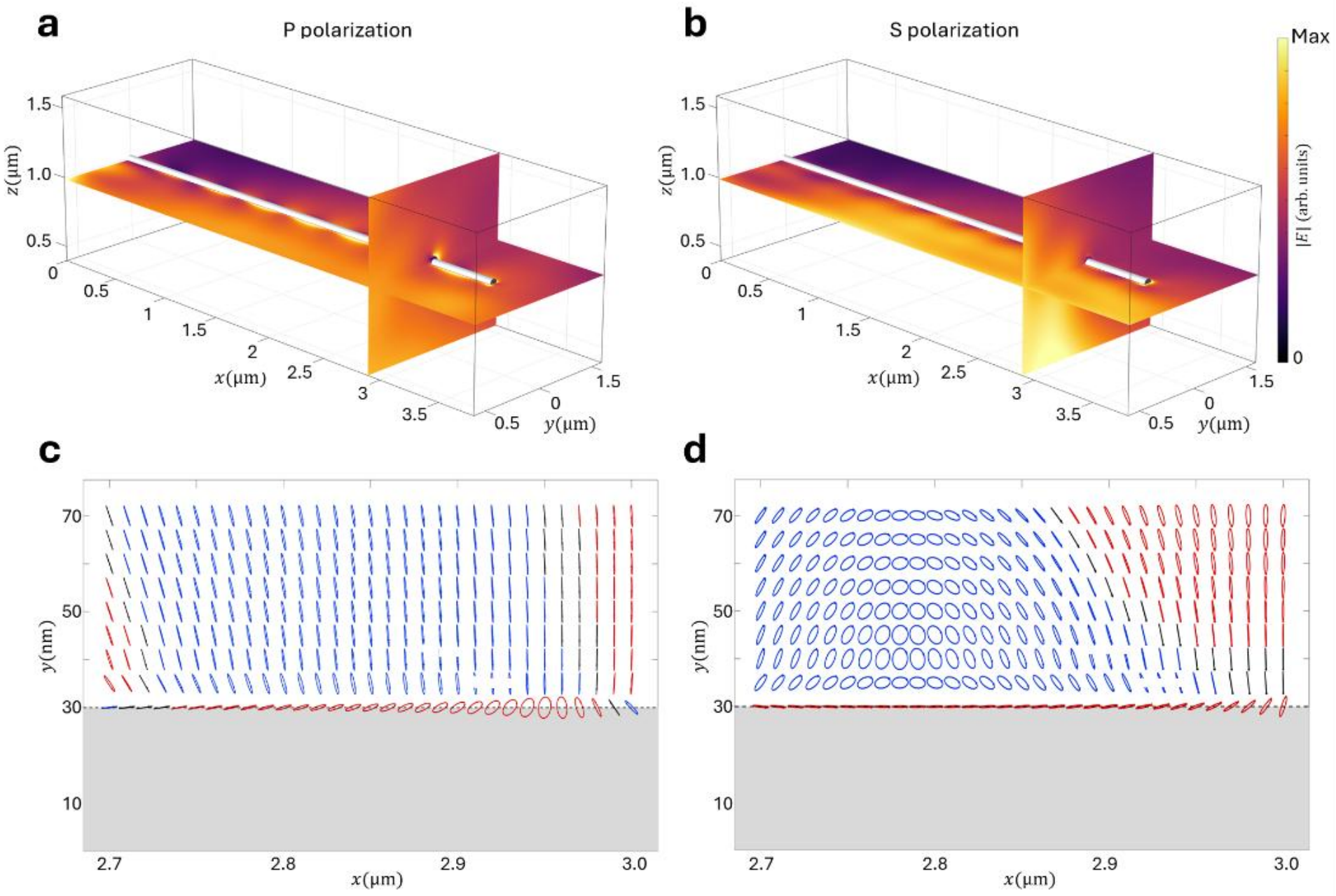

**Figure S5. Three-dimensional FDTD simulation of the plasmonic field around a silver nanowire.** The three-dimensional map of the electric-field amplitude $|E|$ around the nanowire under (a) P- and (b) S-polarized laser excitation. Polarisation ellipses of $E_x$, $E_y$ in ($x–y$ plane) at electron impact position near the silver nanowire surface, each traced over one optical cycle (2.67 fs). Where Red is showing counter-clockwise, blue: clockwise, and black linear rotation of ellipse.

## 3. Near-field-induced electron recoil at the silver nanowire tip

To investigate the electron beam modulation at the tip of the nanowire illuminated by the s-polarized laser pulse we recorded the transmitted electron beam pattern when the beam is focused close to the tip of the silver nanowire (Figures S6 (a, b)). In the absence of laser-induced near-field, the transmitted electron beam has a nearly homogeneous intensity distribution, with a slight reduction in intensity on the side facing the nanowire (Figure S6 (c)). However, the near-field induced by s-polarized laser pulse, results on a pronounced depletion of electron intensity in the electron map in one side, while the opposite side of the distribution remains largely unaffected (Figure S6 (d)). As demonstrated in Supplementary Movie 3, near-filed induced by s-polarized laser pulse has enhanced $E_x$, and $E_y$ transverse fields at the nanowire ends. Due to the relatively large electron probe size with respect to the near-field decaying length, different parts of the beam experience different amplitudes of the spatially nonuniform optical near-field, resulting in varying transverse momentum transfers. Consequently, the near-field-induced recoil redistributes electrons across different scattering angles, producing a partial depletion of the transmitted electron intensity. In our experiment, the electrons that acquire transverse momentum recoil are deflected out of their initial angular range, which reduces the transmitted intensity in the corresponding region of the detector image. The detector image thus maps the spatial overlap between the electron probe and the localized near-field.

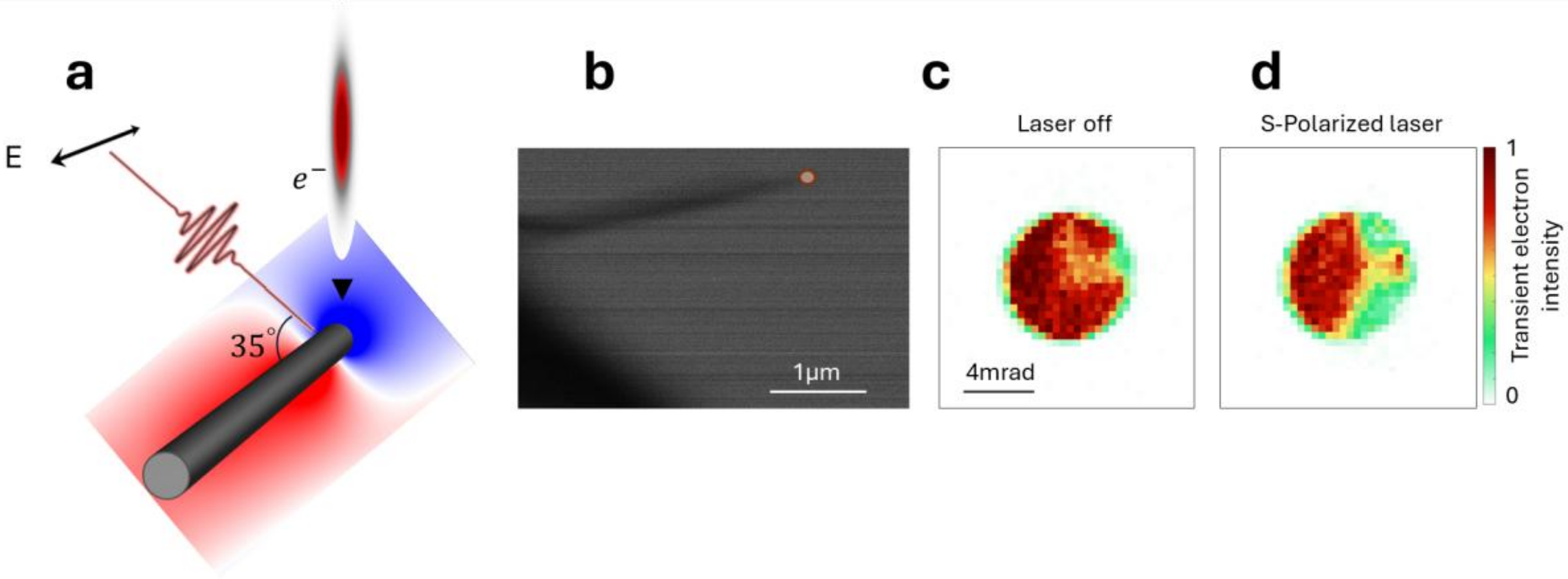

**Figure S.6. Near-field-induced electron deflection at the silver nanowire tip.** (a) Schematic of the experimental configuration, showing the electron probe focused near the tip of a silver nanowire excited by a laser pulse incident at 35°. The colour map represents the spatial distribution of the scalar potential. (b) Bright-field STEM image of the silver nanowire, with the orange dot indicating the electron probe position. (c, d) Normalized intensity distributions of the transmitted electrons recorded using the Timepix3 detector (c) without laser excitation and (d) under s-polarized laser excitation.

## 4. Plasmonic eigenmodes of a silver nanowire

To identify the plasmonic modes excited in our experiment, we calculated the dispersion map of the surface plasmon modes of a silver nanowire with a radius of $R = 30$ nm. The nanowire is modelled as an infinitely long cylinder with relative permittivity $\varepsilon_r(\omega)$ (domain $D_1$) in vacuum. Following the approach developed by Talebi et al. [12], the eigenmodes are obtained from the zeros of the determinant of the matrix:

$$\Delta = \left(\frac{k_\rho}{k_\rho^{D_1}}\right)^2 \left(k_\rho H_m^{(1)} J_m{}' - k_\rho^{D_1} H_m^{(1)\prime} J_m\right)\left(\varepsilon_r k_\rho H_m^{(1)} J_m{}' - k_\rho^{D_1} H_m^{(1)\prime} J_m\right) - \left[\left(\left(\frac{k_\rho}{k_\rho^{D_1}}\right)^2 - 1\right)\frac{m}{R}\frac{k_x}{k_0} H_m^{(1)} J_m\right]^2 = 0, \tag{S.2}$$

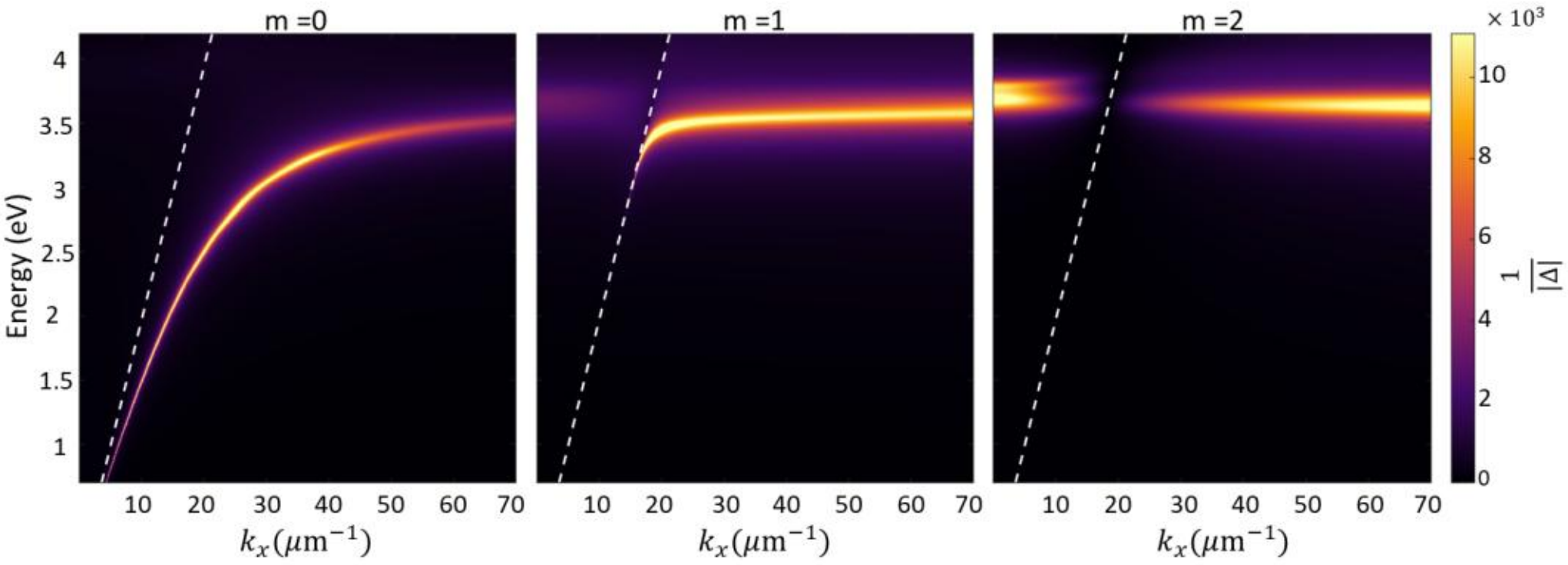

**Figure S.7. Plasmonic eigenmodes of a silver nanowire.** Plamonic dispersion map of the surface plasmon modes m = 0, 1 and 2 of a silver nanowire with a radius of 30 nm. Where $k_x$ is the wavevector along the nanowire axis, and the dashed lines mark the light line in vacuum.

where, $m$ is the azimuthal order of the mode, $k_x$ is the wavevector along the nanowire axis, and $k_0 = \omega/c$. The radial wavevectors inside and outside the nanowire are, respectively,

$$k_\rho^{D_1} = \sqrt{\varepsilon_r k_0^2 - k_x^2}, \qquad k_\rho = \sqrt{k_0^2 - k_x^2}. \tag{S.3}$$

$J_m = J_m\left(k_\rho^{D_1} a\right)$ is the Bessel function, describing the field inside the nanowire, and $H_m^{(1)} = H_m^{(1)}\left(k_\rho a\right)$ is the Hankel function of the first kind, describing the field in the vacume.

Figure S7 demonstarts $1/|\Delta|$ as a function of $k_x$ and photon energy for $m = 0$, 1 and 2, where bright lines indicate the eigenmodes. At the excitation energy of 1.55 eV (800 nm), only the fundamental $m = 0$ surface plasmon polariton (SPP) lies right to the light line and is bound to the nanowire. The higher-order modes ($m = 1,2$) approach the light line and show confinement at $E > 3.2\ \mathrm{eV}$. Solving Equation. (S2) for complex $k_x$ at 1.55 eV yields $k_x \approx (10.48 + 0.0339i)\ \mu\mathrm{m}^{-1}$, corresponding to an effective mode index of $n_{\mathrm{eff}} = \frac{\mathrm{Re}(k_x)}{k_0} \approx 1.335$ and an SPP wavelength of $\lambda_{\mathrm{SPP}} = \frac{2\pi}{\mathrm{Re}(k_x)} \approx 599\ \mathrm{nm}$. Outside the wire, the mode has a characteristic radial decay length of $\frac{1}{\sqrt{k_x^2 - k_0^2}} \approx 144\ \mathrm{nm}$ [13] .

At 800 nm, the slope of the $m = 0$ dispersion branch gives a group velocity of $v_g = \frac{d\omega}{dk_x} \approx 0.61\,c$, corresponding to a travel time of 2.7 fs over the 500 nm between the nanowire tip and the probe position. The imaginary part of the wavevector gives the propagation length of the SPP, $L_{\mathrm{SPP}} = \frac{1}{2\,\mathrm{Im}(k_x)} \approx 14.7\ \mu\mathrm{m}$ [13], corresponding to an intensity decay time $\tau_{SPP} = {}^{L_{\mathrm{SPP}}}/_{v_g} = 81\ \mathrm{fs}$.

## 5. Classical electron deflection

Furthermore, the magnitude of the transverse momentum transfer can be estimated from the classical Lorentz force [14] . For an electron propagating through the enhanced near-field region, the transverse momentum transfer is given by:

$$\Delta p_\perp = -e \int [E_\perp + (v \times B)_\perp] dt \tag{S.4}$$

where $e$ is the elementary charge, $v$ is the electron velocity, and $E$ and $B$ denote the electric and magnetic fields evaluated along the electron trajectory. For an electron propagating along $-z$ with velocity $v$, the transverse components of the Lorentz force are:

$$F_x = -e\left(E_x + vB_y\right), \quad F_y = -e\left(E_y - vB_x\right) \tag{S.5}$$

Taking the transverse field as constant over an effective interaction length $L$, the transverse momentum transfer for small scattering angles is corresponding to the deflection [15] :

$$\theta_{x,y} \approx \frac{\Delta p_{x,y}}{p_0} \approx \frac{eE_{x,y}L}{p_0 v} \tag{S.6}$$

Assuming that the longitudinal momentum remains approximately constant in comparison to the incident momentum, then $p_0 = \gamma m_e v$. For 10 keV electrons, $v$ and $p_0$ are, respectively, $\approx 0.195c$, and $101.6\ {}^{\mathrm{keV}}/_{c}$ .

Using the maximum near-field enhanced field amplitudes ($|E_y| \approx 0.16\ \mathrm{GV\ m^{-1}}$, $|E_x| \approx 0.07\ \mathrm{GV\ m^{-1}}$) we obtain deflection angle of $\theta_y = 2.3$ mrad along the $y$ and $\theta_x = 1$ mrad along the $x$ directions for $L = 288$ nm, corresponding to twice the near-field decay length. This is comparable to the angular positions of the intensity maxima in figure 2(f), where, the transit time of a 10 keV electron through the interaction length of 288 nm is ≈ 4.9 fs, corresponding to ≈ 1.8 optical cycles at 800 nm. During this time, the transverse force changes direction, so that contributions from different parts of the trajectory partially

plays a role, and the resulting momentum transfer depends on the optical phase at which the electron enters the near-field [16]. This behaviour therefore leads to the observation of electron recoil at two deflection angles, leading to a diffraction-like behaviour and a depletion in the middle, since contributions from both positive and negative quiver forces in an oscillation cycle matter.

## 6. Two-dimensional Maxwell–Schrödinger solver

To investigate the interaction between a laser-induced near-field and a free-electron wave packet [17], we have developed a self-consistent numerical framework that solves Maxwell and Schrödinger equations in time dependent loop [18] beyond the non-recoil approximation [19]. For simplicity, we consider here the electron-light interaction in a two-dimensional space (*z-y* plane), with the electron propagating along the *z*-direction. Therefore, we study the near-field role at the cross-section of a nanowire confined to the *z-y* plane, assuming the nanowire has infinite height along the *z*-axis. The plasmonic near-field properties in this framework are computed at each time step using the finite-difference time-domain (FDTD) method, where the silver permittivity is modelled using a Drude model with two critical point functions [18]. Subsequently, the field components are interpolated from the Maxwell domain into the Schrödinger frame. The time evolution of the electron wave packet, ($\psi(\vec{r}, t)$), in the vicinity of the laser-induced near-field is determined by solving the Schrödinger equation with the minimal-coupling Hamiltonian.

$$\hat{H}\ \psi(\vec{r}, t) = i\hbar \frac{\partial \psi(\vec{r}, t)}{\partial t} =$$

$$-\frac{\hbar^2}{2m_0} \nabla^2 \psi(\vec{r}, t) + \frac{-i\hbar e}{m_0} \vec{A}\ (\vec{r}, t) . \nabla \psi(\vec{r}, t) + \frac{e^2}{2m_0} \left| \vec{A}\ (\vec{r}, t) \right|^2 \psi - e\varphi(\vec{r}, t)\ \psi(\vec{r}, t)\ , \tag{S.7}$$

where $\hbar$ is the reduced Planck constant, $m_0$ is the electron rest mass, $e$ is the elementary charge. The electromagnetic field is described by the vector potential $\vec{A}$ and the scalar potential $\varphi$. The first term gives the kinetic energy of a free electron. The second term, describes single-photon interactions, while the third term, quadratic in vector potential accounts for two-photon processes (ponderomotive potential), and the final term gives the scaler potential role [18].

After the interaction, the final electron wave packet is analyzed to extract information on energy modulation and electron recoil. Then, the inelastic scattering cross-section map is calculated using the final electron wavefunction ($\psi_f(z, y, t \to \infty)$), as:

$$\sigma(E, \varphi) = (m_0/\hbar^2) E \left| \tilde{\psi}(E, \varphi; t) \right|^2 \tag{S.8}$$

Where the electron kinetic energy is defined as $E = \hbar^2 k_r^2 / 2m_0$, and the scattering angle is given by $\varphi = \tan^{-1}(k_y/k_z)$, and $\tilde{\psi}$ is the wave packet in the momentum space.

We model the interaction of a Gaussian electron wave packet with a kinetic energy of $10\ \text{keV}$, a longitudinal broadening of $W_L = 460\ \text{nm}$, and a transverse broadening of $W_T = 79\ \text{nm}$ FWHM with a laser pulse at a central wavelength of $\lambda = 800\ \text{nm}$ and a FWHM temporal broadening of $30\ \text{fs}$. The results are demonstrated in the main text, in Fig. 3.